\documentclass[aps,prl,twocolumn,superscriptaddress,nofootinbib,floatfix,longbibliography,preprintnumbers]{revtex4-2}
\usepackage{amsmath,amssymb}
\usepackage{graphicx}
\usepackage{xspace}
\usepackage{xcolor}
\usepackage[colorlinks=true,linkcolor=blue,citecolor=blue,urlcolor=blue]{hyperref}
\usepackage[capitalise]{cleveref}
\graphicspath{{figures/}}
\newcommand{\mref}[1]{\ref{#1}}
\newcommand{\meqref}[1]{\eqref{#1}}
\usepackage{todonotes}

\newcommand{\YFS}{YFS\xspace}
\newcommand{\Sherpa}{S\protect\scalebox{0.8}{HERPA}\xspace}
\newcommand{\Babayaga}{B\protect\scalebox{0.8}{ABA}Y\protect\scalebox{0.8}{AGA}\xspace}
\newcommand{\ACRAICtext}{A\protect\scalebox{0.8}{CRAIC}}
\newcommand{\ACRAIC}{\ifmmode\text{\ACRAICtext}\else\ACRAICtext\fi\xspace}
\newcommand{\ACRAICLLtext}{\ACRAICtext\textsubscript{\textbf{LL}}}
\newcommand{\ACRAICLL}{\ifmmode\text{\ACRAICLLtext}\else\ACRAICLLtext\fi\xspace}
\newcommand{\Ftarget}{\ensuremath{\mathcal{S}}}
\newcommand{\Cimage}{\ensuremath{[\mathcal{S}]_{\rm A}}}
\newcommand{\bet}[1]{\ensuremath{\hat\beta_{#1}}}
\newcommand{\ee}{\ensuremath{e^+e^-}\xspace}
\newcommand{\done}{\mathrm{d}}
\newcommand{\KKMC}{KKMC\xspace}
\newcommand{\FCCee}{FCC-ee\xspace}

\begin{document}

\preprint{MCNET-26-41}

\title{Soft-photon resummation with leading-logarithmic collinear accuracy to all orders}

\author{Alan Price}
\email{alan.price@uj.edu.pl}
\affiliation{Jagiellonian University, ul.\ prof.\ Stanis\l{}awa \L{}ojasiewicza 11, 30-348 Krak\'ow, Poland}

\begin{abstract}
  Precision QED calculations of demonstrated logarithmic accuracy are needed across high-energy physics and are particularly important for future $e^+e^-$ colliders. The most accurate results are typically obtained by means of soft-photon resummation and fixed-order matching using the method of Yennie, Frautschi and Suura. They lack the systematic resummation of collinear logarithms.
  We propose a technique to include leading collinear corrections in these calculations to all orders.
  We also develop a framework to demonstrate the precision of the result through numerical limiting procedures, using analytic closed-form expressions for moments of the radiated energy and its angular distribution as benchmark observables.
  For initial-state radiation the result combines NNLO photonic corrections with soft and leading collinear logarithms to all orders.
  The test reproduces the calculated leading-logarithmic error of the existing soft-photon resummation and shows that it vanishes once the collinear logarithms are included.
\end{abstract}

\maketitle

QED radiative corrections are one of the most important effects to consider in any high-energy physics experiment. The precision target of $\sim10^{-5}$ at future \ee colliders such as \FCCee~\cite{FCC:2018evy,Blondel:2018mad,Jadach:2019bye,Frixione:2022ofv} is a striking example of the accuracy required in their calculation. Most importantly, the parametric accuracy of the calculation in terms of soft and collinear logarithms must be quantifiable. 

Soft logarithms can be computed, resummed and matched to fixed-order results in the Yennie-Frautschi-Suura (YFS) method~\cite{Yennie:1961ad}.
The largest corrections to this approximation are the collinear logarithms $L=\ln(s/m_e^2)$, which generate fixed-order corrections $\eta=\frac{\alpha}{2\pi}(L-1)$ of $\mathcal{O}(10^{-2})$ at the $Z$ pole.
Collinear factorisation sums the effects in electron structure functions~\cite{Gribov:1972ri,Altarelli:1977zs,Kuraev:1985hb,Nicrosini:1986sm,Skrzypek:1990qs,Skrzypek:1992vk,Cacciari:1992pz,Montagna:1996jv,
Frixione:2012wtz,Frixione:2019lga,Bertone:2019hks,Bertone:2022ktl,Stahlhofen:2025hqd,Frixione:2026rii}, but integrates out the photons.
QED parton showers keep the photons~\cite{Fujimoto:1993qh,Munehisa:1995si,Munehisa:1999qi,CarloniCalame:2000pz,CarloniCalame:2001ny,Balossini:2006wc,Davidson:2010ew,Kleiss:2020rcg,Skands:2020lkd,Flower:2026ydf,Kleiss:2017iir} but approximate the soft radiation and its interference.
Calculations based on YFS keep every photon, the exact matrix elements and the interference between all charged legs, and sum the soft logarithms to all orders~\cite{Jadach:1999vf,Jadach:2000ir,Jadach:2001jx,Jadach:2022mbe,Schonherr:2008av,Hamilton:2006xz,Krauss:2022ajk,Price:2025fiu, Price:2026qop}, but their collinear terms are exact only to the order of the matrix elements.
\KKMC adds the leading logarithms up to $\alpha^3L^3$~\cite{Jadach:1999vf,Jadach:2000ir} and a collinearly enhanced exponent adds the collinear term of the form factor~\cite{Jadach:2023pka,Ward:2024syw}, but neither sums the collinear logarithms of the real photons to all orders.

In this Letter we propose a new technique which exploits the fact that soft and collinear effects have different structure.
Soft logarithms are coherent over all charged legs and depend on the hard process through interference effects.
Collinear logarithms factorise leg by leg and are universal at leading logarithm.
Completing a soft resummation with the missing collinear terms therefore needs only universal input, while the converse needs the coherent soft structure of each process.
As a numerical test case we complete \ACRAIC~\cite{Price:2026qop}, an amplitude-level \YFS resummation in \Sherpa~\cite{Sherpa:2024mfk}
built on the coherent exclusive exponentiation of \KKMC~\cite{Jadach:2000ir,Jadach:2022mbe}, with all leading collinear logarithms.
Inspired by recent work on parton showers, where logarithmic accuracy can be tested by the numerical limit, $\alpha_s\to0$ at fixed $\alpha_sL$~\cite{Dasgupta:2018nvj,Dasgupta:2020fwr,vanBeekveld:2022ukn,Herren:2022jej,vanBeekveld:2024wws,vanBeekveld:2026wnj}, we propose observables to validate the logarithmic precision of the calculation by applying the limit $\alpha\to0$ at fixed $\alpha L$.
We provide closed-form analytic results for two types of benchmark observables.
For initial-state radiation our tests measure the leading-logarithmic error of \ACRAIC,
and validate that the completed resummation \ACRAICLL is exact at that order.
Here leading logarithm refers to photon emission at fixed coupling. Lepton pairs and the running of the coupling also enter at $\alpha^nL^n$ from $\alpha^2L^2$ on~\cite{Skrzypek:1992vk,Ablinger:2020qvo} and are left to future work.
Matched at second order, \ACRAICLL combines three ingredients for initial-state radiation, the NNLO photonic corrections, the soft logarithms to all orders, and the leading collinear logarithms to all orders, and it keeps every photon in the final state.

\textit{Collinear completion.}---In coherent exclusive exponentiation~\cite{Jadach:2000ir} one can write the amplitude for $n$ photons with momenta $k_1,\dots,k_n$ outside the soft domain as
\begin{equation}\label{eq:acraic}
  \mathcal M_n=\prod_{i=1}^n\mathfrak s(k_i)\Big[\bet0+\sum_{i}\frac{\bet1(k_i)}{\mathfrak s(k_i)}+\sum_{i<j}\frac{\bet2(k_i,k_j)}{\mathfrak s(k_i)\,\mathfrak s(k_j)}+\dots\Big]\,,
\end{equation}
with $\mathfrak s(k)$ the eikonal amplitude and the residuals $\bet{k}$ the parts that need exactly $k$ photons to be hard.
The infrared-singular soft contributions exponentiate into the form factor $e^{Y}$~\cite{Krauss:2022ajk,Price:2025fiu}.
Each residual carries its virtual corrections to $\ell_k$ loops, and at complete order $r$, $\ell_k=r-k$.

At leading logarithm the radiation off each beam is instead a sequence of branchings $e\to e\gamma$ with probability $\frac{\alpha}{2\pi}P(z)\,\done z\,\done t/t$, with the splitting function $P(z)=(1+z^2)/(1-z)$, and Sudakov factors between them.
We write this shower as a factor $\Ftarget$ on the \YFS photon configuration, as for two showers with different kernels~\cite{Lonnblad:2012hz,Mrenna:2016sih,Bellm:2016voq}.
Each photon is assigned to the nearer beam, and the photons of a beam are ordered in angle, $t_1<\dots<t_n$, with $t_r=\theta_r^2$, $t_0$ at the dead cone and $t_{n+1}$ at the hard scale.
With $x_r$ the momentum fraction of photon $r$, $Z_r=1-\sum_{j\leq r}x_j$ the fraction left after $r$ branchings and $z_r=Z_r/Z_{r-1}$,
\begin{equation}\label{eq:S}
  \Ftarget=\prod_{r}\frac{1+z_r^2}{2}\,\prod_{\rm beams}e^{\eta}\prod_{r}Z_r^{-2\eta(t_r,t_{r+1})}\,,
\end{equation}
with $\eta(t,t')=\frac{\alpha}{2\pi}\ln(t'/t)$.
The first factor is the splitting function divided by the eikonal $2/(1-z)$ that \YFS already uses.
The second is the product of the Sudakov factors $\Pi_Z(t,t')=\exp\{-\eta(t,t')[2\ln(Z/\epsilon)-\frac32]\}$, the probability that a lepton with the fraction $Z$ emits no photon with $x>\epsilon$, divided by the leading-logarithmic \YFS form factor $e^{Y}=e^{-2\eta\ln(1/\epsilon)+\eta/2}$ of the beam.
The cut $\epsilon$ cancels.
Integrated over the photon angles, $\Ftarget$ reproduces the leading-logarithmic structure function of each beam, with the Mellin moments
\begin{align}\label{eq:mellin}
  \int_0^1\done z\,z^{N-1}D(z) & =e^{\eta\gamma(N)}                                         \\
  \gamma(N)                    & =\tfrac32+\tfrac{1}{N(N+1)}-2\big[\psi(N+1)+\gamma_E\big].
\end{align}

The soft photon resummation already contains the expansion of $\Ftarget$ to the order of its residuals.
We compute this expansion, $\Cimage$, by applying to the amplitude of the shower the two steps \ACRAIC applies to any amplitude, the subtraction of the soft limits of the photons and the truncation of the virtual corrections of each residual.
The completed prediction is
\begin{equation}\label{eq:LL}
  \done\sigma_{\ACRAICLL}=\done\sigma_{\ACRAIC}\,\frac{\Ftarget}{\Cimage}\,.
\end{equation}
The correction adds no radiation and changes no momentum.
It multiplies the probability of each photon configuration that \ACRAIC produces, so the order in which \YFS generates the photons does not matter, there is no recoil to distribute and no overlap of phase spaces to remove.
This is the converse of the matching of the QED shower in \Babayaga~\cite{Balossini:2006wc} and of the KrkNLO method for QCD~\cite{Jadach:2011cr,Jadach:2015mza,Sarmah:2024hdk}.

In practice the correction is computed for each event from the photon momenta generated by \YFS.
(i) Each photon is assigned to the nearer beam, and the photons of a beam are ordered in $t_r=\theta_r^2$.
(ii) Their momentum fractions give $Z_r$ and $z_r$, and \cref{eq:S} gives $\Ftarget$.
(iii) At leading logarithm the factor $(1+z_r^2)/2$ of \cref{eq:S} is the helicity average of the collinear splitting amplitudes $a(z_r)=1$ and $z_r$, and the Sudakov factors are the square of the virtual corrections of the amplitude, so $\Ftarget=\langle|\mathcal A|^2\rangle_h$ with $\mathcal A=\prod_ra(z_r)\,[\prod_r\Pi_{Z_r}(t_r,t_{r+1})]^{1/2}$ for each beam.
Its soft limits are subtracted, the residual with $k$ photons is kept to $\ell_k$ powers of $\eta$, and the square averaged over the helicities is $\Cimage$ (Supplemental Material~\cite{SM}).
For \ACRAIC at first order with the one-loop vertex, \cref{eq:acraic} applied to $\mathcal A$ has $\bet0=(1+\eta)\mathcal M_{\rm B}$ and $\bet1(k_r)/\mathfrak s(k_r)=[a(1-x_r)-1]\mathcal M_{\rm B}$, with $\mathcal M_{\rm B}$ the Born amplitude and the one-photon amplitude taken at the fraction $x_r$ of the full beam momentum, and
\begin{equation}\label{eq:SA1}
\begin{split}
  \Cimage&=\frac{1}{|\mathcal M_{\rm B}|^2}\Big\langle\Big|\bet0+\sum_r\frac{\bet1(k_r)}{\mathfrak s(k_r)}\Big|^2\Big\rangle_h\\
  &=\Big(1+\eta-\frac X2\Big)^2+\frac{X^{(2)}}{4}\,,
\end{split}
\end{equation}
with $X=\sum_rx_r$ and $X^{(2)}=\sum_rx_r^2$ over the photons of both beams.
Here $\eta$ is the leading-logarithmic one-loop vertex of the two beams in the amplitude. Every photon comes with one power of $\eta$ from its emission density, so the terms with a single photon give the one-photon factors $[1+(1-x_r)^2]/2$, while the products with $\eta$ and between two photons are of order $\eta^2$.
The difference between $z_r=1-x_r/Z_{r-1}$ and $1-x_r$ belongs to the residuals with more photons.
(iv) The weight of the event is multiplied by $\Ftarget/\Cimage$.
At complete order $r$ the truncated amplitude misses the shower from $\eta^{r+1}$ on, counting one power of $\eta$ for each photon, so $\Ftarget/\Cimage=1+\mathcal O(\eta^2)$ for \ACRAIC at first order with the one-loop vertex and $1+\mathcal O(\eta^3)$ at complete second order, as shown in the Supplemental Material.
Every term of \ACRAIC below this order, its exact matrix elements and virtual corrections included, is unchanged, and from this order on the correction supplies the terms $\alpha^nL^n$.
Soft photons have $z_r\to1$ and leave every $Z_r$ unchanged, so they drop out of $\Ftarget$ and $\Cimage$ alike and the soft resummation is not counted again.
The interference between the legs carries no collinear logarithm.
Since $\Ftarget$ is a product of universal factors of each leg and $\Cimage$ follows from the orders at which \ACRAIC is computed, the completion needs no input that depends on the hard process.
The counting is derived in the Supplemental Material.

\textit{The limit $\alpha\to0$.} As a test case we simulate $\ee\to\nu_\mu\bar\nu_\mu$ at $\sqrt s=M_Z$ with initial-state radiation.
The final state is neutral, so dividing by the Born cross section at the reduced energy $s'$ leaves the convolution of the two beam structure functions, and its moments in $z=s'/s$,
\begin{equation}\label{eq:sigmaN}
  \Sigma_N=\int\done\sigma\,\frac{z^{N-1}}{\sigma_{\rm B}(s')}\,,\qquad \Sigma_N^{\rm LL}\propto e^{2\eta\gamma(N)}\,,
\end{equation}
are known exactly at leading logarithm.
Normalising at $N=2$, the lowest moment with finite variance, removes every $N$-independent factor, and
\begin{equation}\label{eq:deltaN}
  \Delta_N(\alpha)=\frac{\Sigma_N/\Sigma_2}{e^{2\eta[\gamma(N)-\gamma(2)]}}-1
\end{equation}
vanishes at leading logarithm.

At fixed $\sqrt s$ we vary the electron mass, with $L$ from $10$ to $50$ for a scan in $\eta$ and up to $200$ at three values of $\eta$, and set $\alpha=2\pi\eta/(L-1)$.
The electron mass regulates the collinear region and $L$ is a physical logarithm.
We define leading-logarithmic accuracy through the expansion of an observable in $\alpha$ at fixed $m_e^2/s\ll1$, up to corrections suppressed by powers of $m_e^2/s$, as the exactness of the coefficients of $\alpha^nL^n$.
The limit $\alpha\to0$ at fixed $\eta$ isolates these coefficients.
It takes $m_e^2/s=e^{-L}$ to zero while the mass stays finite at every point and keeps regulating the collinear region, and the soft region is bounded by the infrared cutoff of \YFS, which does not depend on the mass.
No collinear singularity is reached, and the power corrections in $m_e^2/s$ vanish faster than any power of $\alpha$.
A term $\alpha^nL^n$ is a function of $\eta$ and survives the limit, while a term $\alpha^nL^{n-k}$ with $k\geq1$ vanishes like $\alpha^k$.
With the coupling not renormalised these form a power series in $\alpha$, which we truncate after the quadratic term,
\begin{equation}\label{eq:fit}
  \Delta_N(\alpha)=a_N+b_N\,\alpha+c_N\,\alpha^2\,.
\end{equation}
The intercept is the leading-logarithmic error, $a_N=\delta_N(\eta)=\sum_{n\geq2}d_{N,n}\eta^n$, with $d_{N,n}$ the error on the coefficient of $\alpha^nL^n$.
\ACRAIC at first order misses the series from $d_{N,2}$, at second order from $d_{N,3}$, and \ACRAICLL must have $\delta_N=0$.
We extract the coefficients by fitting $a_N/\eta^2=d_{N,2}+d_{N,3}\,\eta$.

The deficit of \ACRAIC can also be calculated, by averaging $\Cimage/\Ftarget$ over the leading-logarithmic shower, which uses no part of the simulation.
For \ACRAIC at first order with the one-loop vertex the average is closed-form (Supplemental Material),
\begin{equation}\label{eq:d2}
  d_{N,2}=-4\big[\psi'(N)-\psi'(2)\big]+R(N)-R(2)\,,
\end{equation}
with $R(N)=(4N^3+8N^2+6N+4)/[N^2(N+1)^2]$.
The term $-4\psi'(N)$ arises because \YFS distributes its photons as a Poisson process in the fraction of the original beam momentum, so that the fractions add, while the shower branches in the fraction still left, so that they multiply.
The rational part is the truncation of the residuals.
The closure $C_N=\Delta_N(\ACRAICLL)-\Delta_N(\ACRAIC)$ must have as its intercept minus the calculated deficit and checks that the correction acts on the photon configurations as designed.

\begin{figure}[t]
  \centering
  \includegraphics[width=\columnwidth]{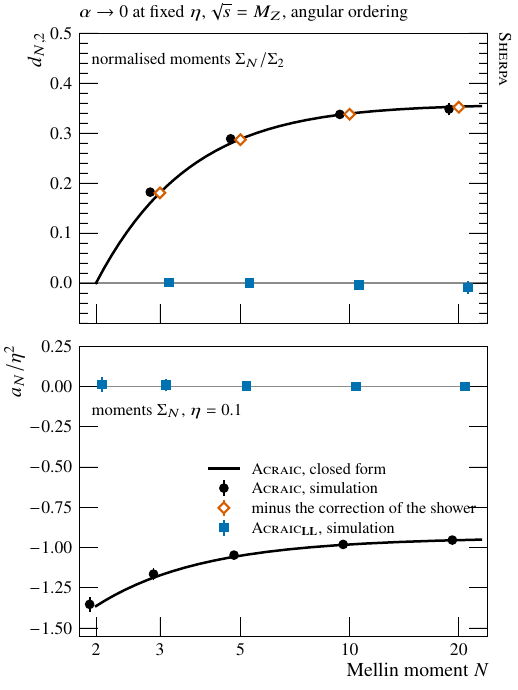}
  \caption{Leading-logarithmic error against the moment $N$.
  Top, the first missing coefficient $d_{N,2}$ of the normalised moments, with \cref{eq:d2} (line) and the closure $-C_N$ (diamonds).
  Bottom, $a_N/\eta^2$ for the moments themselves at $\eta=0.1$.
  Uncertainties include the fit model.}
  \label{fig:vsN}
\end{figure}

\begin{figure}[t]
  \centering
  \includegraphics[width=\columnwidth]{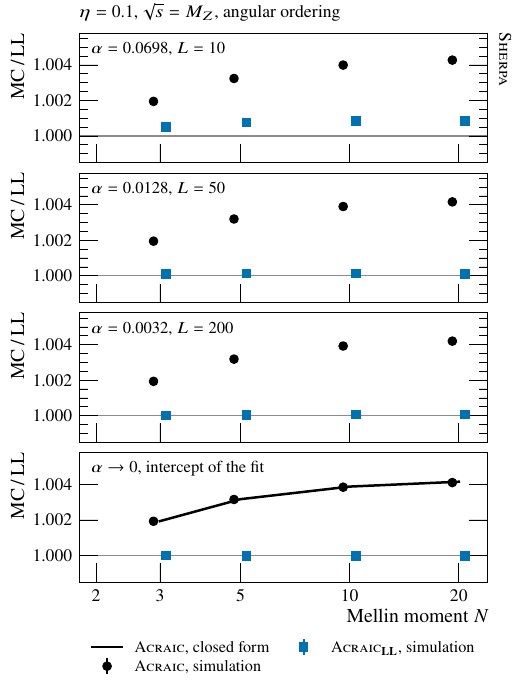}
  \caption{Approach to the limit at $\eta=0.1$.
  The normalised moments divided by their leading-logarithmic values, $1+\Delta_N$, for three values of $\alpha$, and the intercept of the fit~\eqref{eq:fit} over $L$ from $10$ to $200$ (bottom).}
  \label{fig:approach}
\end{figure}

\textit{Moments.}---\Cref{fig:vsN} shows the first missing coefficient against $N$.
For \ACRAIC the extrapolated $d_{N,2}$ agrees with the calculation for every moment.
For \ACRAICLL it is compatible with zero for every moment and every fit model, within a few $10^{-2}$ of its value in \ACRAIC, and the closure reproduces the calculation (Fig.~\ref{s:fig:coeff} for $N=10$).
For the moments themselves the intercepts at $\eta=0.1$ agree with the all-order calculation for \ACRAIC and vanish for \ACRAICLL within a few $10^{-2}$ of its deficit.
\Cref{fig:approach} shows how the limit is reached.
\ACRAIC stays at its calculated deficit at every value of $\alpha$, while \ACRAICLL approaches the exact value linearly in $\alpha$, through a next-to-leading-logarithmic term that the correction changes and that is not claimed.
Ordering the photons in transverse momentum~\cite{Herren:2022jej} instead of angle gives intercepts at $\eta=0.1$ that are also compatible with zero (Fig.~\ref{s:fig:ktorder}). Only the slope in $\alpha$ changes, since the choice of the ordering variable first matters at next-to-leading logarithm.

\begin{figure}[t]
  \centering
  \includegraphics[width=\columnwidth]{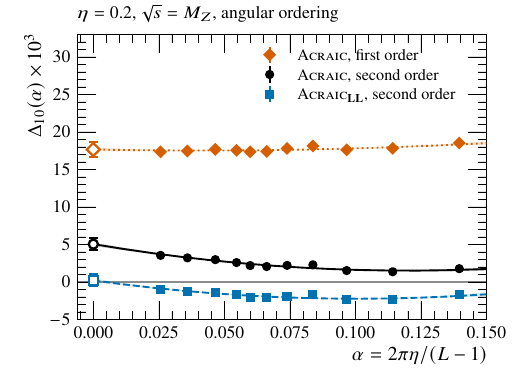}
  \caption{Approach to the limit at $\eta=0.2$ for first and second order.
  Open symbols are the intercepts of the fits~\eqref{eq:fit}.}
  \label{fig:order2}
\end{figure}

\textit{Convergence with the matched order.}---Each order matched in \ACRAIC moves its first missing term up by one power of $\eta$, from $d_{N,2}\,\eta^2$ at first order to $d_{N,3}\,\eta^3$ at complete second order (NNLO)~\cite{Berends:1987ab,Penin:2005eh,Jadach:2001jx}, while \ACRAICLL has none of them at either order.
\Cref{fig:order2} tests this at $\eta=0.2$, large enough to resolve the second-order error.
The intercept of \ACRAIC at second order is several times smaller than at first order and agrees with the calculation, and that of \ACRAICLL at second order is compatible with zero. Both hold for every moment, and more precisely in the difference to first-order \ACRAIC on the same photon configurations (Fig.~\ref{s:fig:order2}).
At finite $\alpha$ all three keep next-to-leading logarithms, which vanish in the limit.
The soft-photon resummation thus converges to the leading-logarithmic result order by order, and \ACRAICLL supplies what is left at any order.
At the $Z$ pole, where $\eta$ is several times smaller, what is left from photon emission at second order is $\sim10^{-5}$, the level of the precision required at \FCCee.

\textit{Angular distribution.}---The moments of $z$ integrate over the photon angles.
The angular structure of the cascade is tested by the energy radiated as a function of the angle.
We measure the angle $\theta$ of each photon to its beam by the fraction of the collinear logarithm below it,
\begin{equation}\label{eq:tau}
  \tau=\frac{\ln(\theta^2/\theta_0^2)-1}{L-1}\,,\qquad \theta_0=\frac{m_e}{E}\,,
\end{equation}
which runs from zero near $\theta_0$ to one at wide angle and has a limit at fixed $\eta$.
In the angle-ordered cascade a photon emitted at $\tau$ comes from a lepton already depleted by the photons at smaller angles.
With $\Sigma[x]$ defined as $\Sigma_2$ with the energy fractions of the photons summed, the jet calculus~\cite{Konishi:1979cb,Konishi:1978ax} gives the flow per unit $\tau$, derived in the Supplemental Material,
\begin{equation}\label{eq:eflow}
  \frac{1}{\Sigma_2}\frac{\done\Sigma[x]}{\done\tau}=\frac{3\eta}{2}\,e^{\eta\tau[\gamma(3)-\gamma(2)]}\,.
\end{equation}
The flow is a one-point energy correlator, and \cref{eq:eflow} is the abelian limit of the leading-logarithmic nucleon energy correlator of QCD~\cite{Liu:2022wop} at $N=2$, and at fixed coupling it is a power law in the angle, as the energy--energy correlator of collinear QCD jets~\cite{Konishi:1978ax,Dixon:2019uzg} and the energy in a cone of small radius~\cite{Dasgupta:2014yra}.

\begin{figure}[t]
  \centering
  \includegraphics[width=\columnwidth]{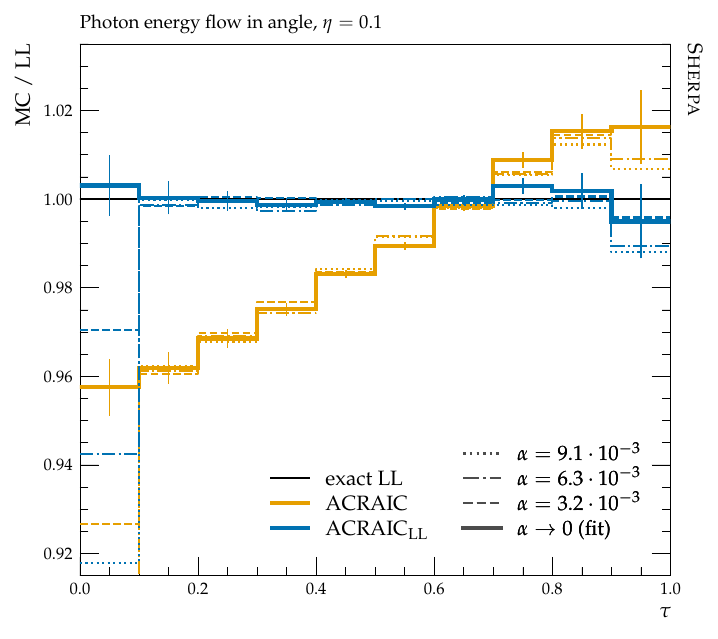}
  \caption{Photon energy flow in angle at $\eta=0.1$, divided by its leading-logarithmic value \cref{eq:eflow}, per bin of $\tau$.}
  \label{fig:eflow}
\end{figure}

\Cref{fig:eflow} shows the ratio to \cref{eq:eflow} at $\eta=0.1$ for three values of $\alpha$, and its intercept in each bin.
\ACRAIC converges to a distribution that is flat in $\tau$ and therefore tilted against the exact one by $e^{-\eta\tau[\gamma(3)-\gamma(2)]}$, with the slope of the exact distribution within the uncertainties.
It generates its photons independently, with energies relative to the full beam, and so lacks the depletion, a correlation of two hard photons that enters at order $\eta^2$.
\ACRAICLL converges to the exact distribution in every bin.
The bins at the edges of the range carry finite-mass corrections of order $1/(L-1)$, which vanish in the limit.
Since $\Ftarget$ and $\Cimage$ of the beams do not depend on the hard process and the Born cross section at $s'$ is divided out, the result holds for initial-state radiation in any process.

\textit{Conclusions.}---An amplitude-level soft-photon resummation can be completed with all leading collinear logarithms of photon emission by a factor that is universal at leading logarithm, depends on the resummation only through the orders it computes, and changes no momentum, and the result can be tested rather than argued.
In the limit $\alpha\to0$ at fixed $\alpha L$ the leading-logarithmic error of \ACRAIC is measured and agrees with a closed-form calculation, and that of \ACRAICLL vanishes, for the moments of the radiated energy and for its angular distribution.
At complete second order the error of \ACRAIC is smaller by one power of $\eta$, and the completion removes it as well.
The result for initial-state radiation includes the NNLO photonic corrections and resums both the soft and the leading collinear logarithms to all orders.
The completion matters wherever the leading logarithms beyond the matched order are not below the target precision.
At the energies of \FCCee this holds even at complete second order. They are $\sim10^{-5}$ in the energy spectrum of the radiation, which enters the line shape of the $Z$ and the threshold scans of $W$ pairs and top quarks. In the angular distribution of the photons, which enters photon tagging in $\ee\to\nu\bar\nu\gamma$ and the radiative return to the $Z$, the missing logarithms are larger, $\sim10^{-4}$.
The test developed in this Letter needs only a calculation in which the electron mass and the coupling can be varied and an observable whose leading-logarithmic value is known.
We propose it as a common benchmark for the logarithmic accuracy of QED calculations of any construction.
The slope of the approach to the limit is a next-to-leading-logarithmic quantity, which can be compared with the next-to-leading-logarithmic electron structure functions~\cite{Frixione:2019lga,Bertone:2019hks,Bertone:2022ktl,Schnubel:2025ejl} and initial-state radiators~\cite{Blumlein:2011mi,Blumlein:2020jrf,Ablinger:2020qvo,Arbuzov:2024tac}, built on the two-loop splitting functions~\cite{Curci:1980uw,deFlorian:2016gvk}.
Final-state radiation is left to future work.

\begin{acknowledgments}
  The work of the author is supported by grant No.\ 2023/50/A/ST2/00224 of the National Science Centre (NCN), Poland.
  The author gratefully acknowledges the Polish high-performance computing infrastructure PLGrid (HPC Center: ACK Cyfronet AGH) for providing computer facilities and support within computational grant no.\ PLG/2026/019132.
  The author thanks Stefan H\"oche for a detailed reading of the manuscript, and Frank Krauss, Daniel Reichelt and Marek Sch\"onherr for helpful conversations.
  The author used Claude (Anthropic) to assist with the numerical tests and with editing the text, and takes full responsibility for the content.
\end{acknowledgments}

\textit{Data availability.}---The method is implemented in \Sherpa. The run cards, the analysis code and the numerical results are available from the author on reasonable request.

\bibliography{main}

\clearpage
\onecolumngrid
\begin{center}\textbf{\large Supplemental Material}\end{center}
\twocolumngrid
\setcounter{equation}{0}\setcounter{figure}{0}\setcounter{section}{0}
\renewcommand{\theequation}{S\arabic{equation}}
\renewcommand{\thefigure}{S\arabic{figure}}
\setcounter{table}{0}\renewcommand{\thetable}{S\Roman{table}}
\renewcommand{\thesection}{S\arabic{section}}

\section{Counting of the logarithms}\label{s:logs}

We show that Eq.~\meqref{eq:LL} is a multiplicative matching of \ACRAIC to the leading-logarithmic shower, in three steps.
At leading logarithm the \YFS density can be written in the variables of the shower, and its ratio to the shower is $\Ftarget$.
\ACRAIC contains this ratio up to a known order in $\eta$.
The correction factor then starts at that order.
The beams factorise, so we consider one, with its photons ordered in angle and $\done\eta_r=\frac{\alpha}{2\pi}\,\done t_r/t_r$.

\textit{The \YFS density in shower variables.}---At leading logarithm \YFS emits the photons of a beam independently, each with the eikonal kernel in its fraction of the original beam momentum, so that the fractions add, $Z_n=1-\sum_rx_r$.
With the variables of Eq.~\meqref{eq:S}, $x_r=Z_{r-1}(1-z_r)$ and $\done x_r/x_r=\done z_r/(1-z_r)$ at fixed $Z_{r-1}$, so the kernel is the same in $z_r$, $P_{\rm eik}(z)=2/(1-z)$, and the ordering in angle absorbs the $1/n!$ of independent emission.
The \YFS density then has the form of an emission sequence with the kernel $P_{\rm eik}$ and the no-emission probability of the full beam, and the leading-logarithmic shower the same form with the kernel $P(z)$ and the Sudakov factors of Eq.~\meqref{eq:S},
\begin{equation}\label{s:pyfs}
\begin{split}
  \done P_{\rm YFS}&=e^{-2\eta\ln\frac1\epsilon+\frac\eta2}\prod_{r}\done\eta_r\,P_{\rm eik}(z_r)\,\done z_r\,,\\
  \done P_{\rm PS}&=\prod_{r}\Pi_{Z_r}(t_r,t_{r+1})\prod_{r}\done\eta_r\,P(z_r)\,\done z_r\,.
\end{split}
\end{equation}
Their ratio is a product of the ratios of the kernels, $(1+z_r^2)/2$, and of the no-emission probabilities of the intervals, $Z_r^{-2\eta(t_r,t_{r+1})}$ times constants that multiply to $e^{\eta}$, which is Eq.~\meqref{eq:S},
\begin{equation}\label{s:PS}
  \done P_{\rm PS}=\Ftarget\,\done P_{\rm YFS}\,.
\end{equation}
This is the identity that relates two showers with different kernels~\cite{Lonnblad:2012hz,Mrenna:2016sih,Bellm:2016voq}.

\textit{\ACRAIC as a truncation of $\Ftarget$.}---When the photons are strongly ordered in angle the amplitude factorises into $\mathcal M_{\rm B}\prod_r\mathfrak s(k_r)$ times the leading-logarithmic amplitude $\mathcal A$ of the Letter, with $\Ftarget=\langle|\mathcal A|^2\rangle_h$.
The decomposition of Eq.~\meqref{eq:acraic} is linear in the amplitude, and applied to $\mathcal A$ it returns $\Ftarget$ if every residual is kept in full.
\ACRAIC keeps the residual with $k$ photons to $\ell_k$ loops, so its leading-logarithmic content is $\Cimage\,\done P_{\rm YFS}$ with
\begin{equation}\label{s:SAall}
  \Cimage=\frac{1}{|\mathcal M_{\rm B}|^2}\Big\langle\Big|\sum_{k}\sum_{|S|=k}\frac{\big[\bet{k}(S)\big]_{\ell_k}}{\prod_{i\in S}\mathfrak s(k_i)}\Big|^2\Big\rangle_h\,,
\end{equation}
where $S$ runs over the sets of $k$ photons, $[\,\cdot\,]_\ell$ keeps the virtual corrections to $\ell$ loops, and the sum over $k$ stops at the last residual that \ACRAIC builds.
Equation~\meqref{eq:SA1} is the case of first order with the one-loop vertex.

Each loop brings one power of $\eta$, and each photon of a residual brings one more through its $\done\eta_r$, since a residual vanishes when one of its photons is soft or outside the collinear region.
The first term that the truncation removes from the residual with $k$ photons is therefore of order $\eta^{k+\ell_k+1}$, and a residual that is not built is missed from $\eta^{k}$ on.
With $p$ the smallest of these orders,
\begin{equation}\label{s:order}
  \Ftarget\,\done P_{\rm YFS}=\Cimage\,\done P_{\rm YFS}\,\big[1+\mathcal O(\eta^p)\big]\,,
\end{equation}
where the order counts the powers of $\eta$ together with the photons that carry them.
At complete order $r$, $\ell_k=r-k$ and $p=r+1$.
Equation~\meqref{eq:LL} is thus a multiplicative matching~\cite{Jadach:2011cr}.
It leaves every term of \ACRAIC below $\alpha^p$ unchanged, its exact matrix elements and virtual corrections included, and from $\alpha^p$ on it replaces the leading logarithms of \ACRAIC by those of the shower.

\section{The first missing coefficient}\label{s:d2}

\begin{figure}[tb]
  \centering
  \includegraphics[width=\columnwidth]{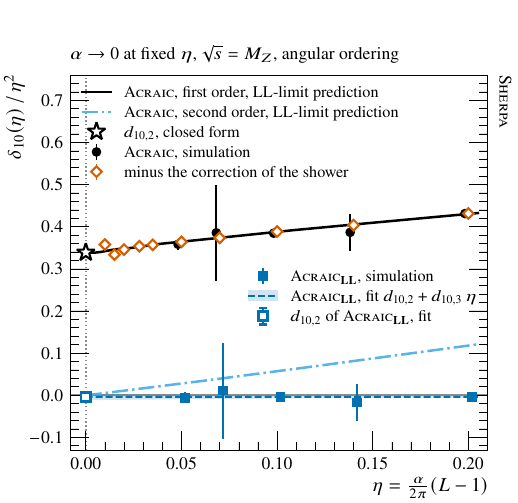}
  \caption{$\delta_{10}(\eta)/\eta^2$ against $\eta$, calculated (lines), from the intercepts (circles and squares) and from the closure (diamonds).
  The band is the linear fit to \ACRAICLL.}
  \label{s:fig:coeff}
\end{figure}

For \ACRAIC at first order with the one-loop vertex, $\ell_0=1$ and $\ell_1=0$. At leading logarithm $\bet0=(1+\eta)\mathcal M_{\rm B}$, the one-loop vertex of the two beams, and $\bet1(k_i)/\mathfrak s(k_i)=[a(1-x_i)-1]\mathcal M_{\rm B}$, which is $0$ or $-x_i\mathcal M_{\rm B}$ for the two helicities, so
\begin{equation}\label{s:SA}
\begin{split}
  \Cimage&=\frac{1}{|\mathcal M_{\rm B}|^2}\Big\langle\Big|\bet0+\sum_i\frac{\bet1(k_i)}{\mathfrak s(k_i)}\Big|^2\Big\rangle_h\\
  &=\Big(1+\eta-\frac X2\Big)^2+\frac{X^{(2)}}4\,,
\end{split}
\end{equation}
with $X=\sum_ix_i$ and $X^{(2)}=\sum_ix_i^2$ over the photons of both beams.
The one-photon amplitude is taken at the fraction $x_i$ of the full beam momentum, and the difference between $z_i=1-x_i/Z_{i-1}$ and $1-x_i$ belongs to the residuals with two or more photons, which this order does not build.
Besides the vertex and the single-photon factors $\chi(x_i)=[1+(1-x_i)^2]/2$, squaring at the end gives three terms of order $\eta^2$, the square of the vertex $\eta^2$, its interference with the residuals $-\eta X$, and the interference of two residuals $\frac12\sum_{i<j}x_ix_j$.
$\Cimage$ and $z^{N-1}$ do not depend on the angles, so in the limit the photons of a beam are independent with the density $\beta\,\done x/x$, $\beta=2\eta$.
The fraction $X_l$ radiated by beam $l$ then has the density and moments
\begin{align}
  \rho(X)&=\frac{e^{-\beta\gamma_E}}{\Gamma(\beta)}\,X^{\beta-1}\,,\label{s:rho}\\
  E_N&=\int_0^1\done X\,\rho(X)\,(1-X)^{N-1}=\frac{e^{-\beta\gamma_E}\,\Gamma(N)}{\Gamma(N+\beta)}\,,\label{s:EN}
\end{align}
and singling out one photon,
\begin{equation}\label{s:X2}
  \big\langle X^{(2)}_l(1-X_l)^{N-1}\big\rangle=\frac{\beta\,E_N}{(N+\beta)(N+\beta+1)}\,.
\end{equation}
With $z=(1-X_1)(1-X_2)$ the moments of \ACRAIC are
\begin{equation}\label{s:QN}
\begin{split}
  \Sigma_N&=e^{\eta}E_N^2\,Q_N\,,\\
  Q_N&=\Big(1+\eta-\frac{2\eta}{N+2\eta}\Big)^2\\
  &\quad+\frac{2\eta\,(N+\eta)}{(N+2\eta)^2(N+2\eta+1)}\,,
\end{split}
\end{equation}
exact in $\eta$, with $e^\eta$ from the form factor. Expanding to second order, with $\psi'(N)=\sum_{k\geq0}(N+k)^{-2}$ and $R(N)=(4N^3+8N^2+6N+4)/[N^2(N+1)^2]$,
\begin{equation}\label{s:exp}
  \ln\Sigma_N=2\eta\gamma(N)+\kappa_2(N)\,\eta^2+\mathcal O(\eta^3)\,,
\end{equation}
with $\kappa_2=R-1-4\psi'$, where $-4\psi'$ comes from $E_N^2$ and $R-1$ from $Q_N$. First-order \ACRAIC is exact at order $\eta$, and $d_{N,2}=\kappa_2(N)-\kappa_2(2)$ is Eq.~\meqref{eq:d2}.
\Cref{s:fig:coeff} compares this calculation with the test for $N=10$, including the closure $C_N=\Delta_N(\ACRAICLL)-\Delta_N(\ACRAIC)$, which must have the intercept $-\delta_N$ with $\Delta_N$ of Eq.~\meqref{eq:deltaN}. The closure follows the calculation at every $\eta$, the intercept of \ACRAIC agrees with it where it is resolved, and the intercept of \ACRAICLL is compatible with zero.

\section{Choice of the ordering variable}\label{s:order-variable}

\begin{figure}[tb]
  \centering
  \includegraphics[width=\columnwidth]{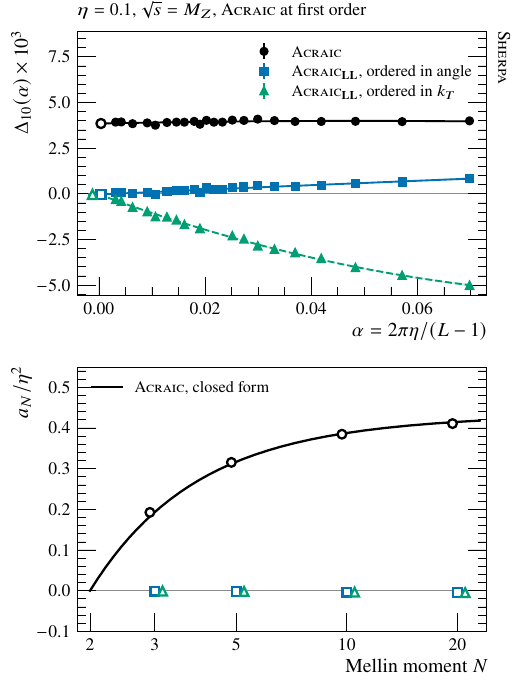}
  \caption{The test at $\eta=0.1$ for two ordering variables.
  Top, $\Delta_{10}$ with the fits of Eq.~\meqref{eq:fit} over $L$ from $10$ to $200$ and their intercepts (open).
  Bottom, the intercepts divided by $\eta^2$.}
  \label{s:fig:ktorder}
\end{figure}

Ordering in transverse momentum uses $t=2\,(p\cdot k)(k\cdot K)/(p\cdot K)$ in Eq.~\meqref{eq:S}, with the beam momentum $p$ and the recoiling final state $K$~\cite{Herren:2022jej}.
For a collinear photon it differs from the squared angle by a function of the momentum fraction, which carries no collinear logarithm.
In \cref{s:fig:ktorder} the intercepts are compatible with zero in both orderings, and the different slopes in $\alpha$ indicate the size of the next-to-leading logarithms left open.

\section{Second order}\label{s:order2}

\begin{figure}[tb]
  \centering
  \includegraphics[width=\columnwidth]{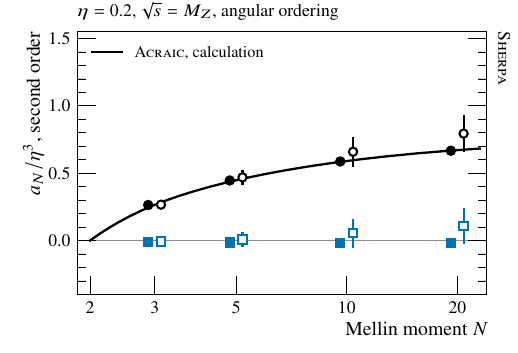}
  \caption{Intercepts at complete second order and $\eta=0.2$ for \ACRAIC (circles) and \ACRAICLL (squares), from the fit of Fig.~\mref{fig:order2} (open) and from the difference to first order (filled).}
  \label{s:fig:order2}
\end{figure}

Complete second order adds the two-loop vertex~\cite{Penin:2005eh}, the one-loop correction to single emission~\cite{Jadach:2001jx} and the tree-level residual of two photons~\cite{Price:2026qop}.
\Cref{s:fig:order2} shows the intercepts for all moments, from the fit of Fig.~\mref{fig:order2} and from the difference to first-order \ACRAIC, whose limit is known from \cref{s:QN}.
The fits use ten values of $L$ from $10$ to $36$, and the fit of Fig.~\mref{fig:order2} also includes $L=50$.
The correction uses the six hardest photons, which lowers \ACRAICLL by $\sim10^{-4}$, within the uncertainty.

\section{Energy flow in angle}\label{s:sec-eflow}

\textit{The flow.}---The flow follows from the jet calculus~\cite{Konishi:1979cb,Konishi:1978ax} for a space-like cascade, and for $n=1$ it is the abelian limit ($C_F\to1$, no pair production, fixed coupling) of the leading-logarithmic nucleon energy correlator~\cite{Liu:2022wop} at $N=2$.
The photon at $\tau$ is emitted by a lepton whose density at the moment $N+n$ has evolved to $\tau$, $e^{\eta\tau\gamma(N+n)}$, with the splitting weighted by the fraction $u$ kept and $(1-u)^n$ radiated,
\begin{equation}\label{s:Dn}
\begin{split}
  D_n&=\int_0^1\done u\,(1+u^2)\,u\,(1-u)^{n-1}\\
  &=\frac{1}{n(n+1)}+\frac{6}{n(n+1)(n+2)(n+3)}\,,
\end{split}
\end{equation}
per $\eta\,\done\tau=\frac{\alpha}{2\pi}\done\theta^2/\theta^2$, and the lepton then evolves to the hard scale with $\gamma(N)$, which the normalisation to $\Sigma_2$ cancels together with the other beam.
Adding both beams,
\begin{equation}\label{s:eflow}
  \frac{1}{\Sigma_2}\frac{\done\Sigma[x^n]}{\done\tau}=2\eta D_n\,e^{\eta\tau\Delta g_n}\,,\qquad \Delta g_n=\gamma(n+2)-\gamma(2)\,.
\end{equation}
For $n=1$, $D_1=\gamma(2)-\gamma(3)=\frac34$, which gives Eq.~\meqref{eq:eflow}, a power law $F_1\propto\theta^{-3\alpha/(4\pi)}$ like the collinear energy--energy correlator~\cite{Konishi:1978ax,Dixon:2019uzg}.

\end{document}